\documentclass[aip,cha,amsmath,amssymb,reprint,longbibliography,floatfix]{revtex4-2}

\usepackage{graphicx}
\usepackage{bm}

\newcommand{\RR}{\mathrm{RR}}
\newcommand{\gt}{\tilde{g}}

\begin{document}

\title{Symmetry from recurrences: Generalized recurrence plots that find the unknown symmetries of chaotic attractors}

\author{Arturo C. Marti}
\email{marti@fisica.edu.uy}
\affiliation{Instituto de F\'{\i}sica, Facultad de Ciencias, Universidad de la Rep\'ublica, Igu\'a 4225, Montevideo 11400, Uruguay}

\author{E. D. Leonel}
\affiliation{Departamento de F\'{\i}sica, Universidade Estadual Paulista (UNESP), Av.~24A 1515, Rio Claro, S\~ao Paulo, Brazil}

\date{\today}

\begin{abstract}
Discrete symmetries organize the dynamics of many nonlinear systems, but recurrence analysis can test them in data only if the symmetry operation is known beforehand. Here we remove that requirement. We define the generalized recurrence between two states as the coincidence of one of them with the image of the other under a linear map $g$, so that the ordinary recurrence plot corresponds to the identity and every candidate symmetry has its own pattern. A symmetry is then a map for which the trajectory recurs with its own image as often as with itself, and finding it becomes an optimization problem over the coefficients of $g$. We solve it with a Metropolis search that starts from random Gaussian matrices and reads nothing but a three-column time series. The search returns $(x,y,z)\mapsto(-x,-y,z)$ for the Lorenz attractor, the point reflection for the chaotic two-well regime of the driven Duffing--Holmes oscillator, and the rotation by $2\pi/3$ and its inverse for the cyclically symmetric Halvorsen attractor, even when a linear mixture of its variables hides the symmetry. In about three hundred independent searches no spurious symmetry was found, and the matrices were typically recovered to better than $10^{-2}$. When the attractor breaks the symmetry of the equations, as in the one-well regime of the oscillator, the search returns only the identity. The method is model-free and interpretable, and it reports the symmetry of the observed dynamics, not that of the equations.
\end{abstract}

\maketitle

\section{Introduction}

Many of the model systems of nonlinear dynamics are symmetric. The Lorenz equations\cite{lorenz1963} are unchanged by $(x,y,z)\mapsto(-x,-y,z)$, and this twofold symmetry shapes the familiar two-winged attractor.\cite{gilmore2007} The periodically driven Duffing--Holmes oscillator\cite{holmes1979,guckenheimer1983} is invariant under a sign reversal of position and velocity combined with a shift of half a driving period, a symmetry that selects its antiperiodic orbits and controls the way they lose stability.\cite{marti2026apd} The system of Halvorsen,\cite{sprott2010} whose equations are unchanged by a cyclic permutation of the three variables, has a threefold symmetry, a rotation by $2\pi/3$ about the diagonal of phase space. A symmetry of the equations, however, is not necessarily a symmetry of the motion: an attractor is either invariant under the symmetry or one member of a set of conjugate attractors exchanged by it,\cite{chossat1988,melbourne1993} and which of the two situations holds depends on the parameters and, when attractors coexist, on the initial condition.

Deciding between these alternatives from data is an old problem. Barany, Dellnitz, and Golubitsky\cite{barany1993} introduced observables, called detectives, that determine the symmetry of an attractor within a given group. Schneider and Grassberger\cite{schneider1997} addressed the same question with the cross-correlation sum of Kantz,\cite{kantz1994} which measures the overlap between the attractor and its image under each element of the group, and more recent methods measure the distance between the two by optimal transport.\cite{cisternas2025,ghanem2025} Recurrence plots\cite{eckmann1987,marwan2007} and their bivariate extension, the cross recurrence plot,\cite{marwan2002} offer a complementary, geometric route. Girault\cite{girault2015} related the symmetries of a time series to new kinds of recurrence, and Marghoti \textit{et al.}\cite{marghoti2024} quantified from recurrences the involution symmetries of chaotic attractors, that of the Lorenz system among them. All these approaches share a premise: the symmetry operation, or at least a group or a list of candidates that contains it, must be supplied by the user. In an experiment, such as an electronic realization of a nonlinear oscillator,\cite{gargiulo2026} that information is often exactly what is missing.

Methods that dispense with this information are recent, and they take a different route. Machine-learning methods have been proposed to uncover hidden symmetries from data,\cite{liu2022} at the price of training a neural network whose answer is not easy to interpret. For dynamical systems, Calvo-Barl\'es, Rodrigo, and Mart\'{\i}n-Moreno\cite{calvobarles2025} obtain the finite group of linear symmetries, that of the Lorenz system among others, by optimizing matrices under which the vector field is equivariant; the field is evaluated from the time derivatives of the trajectory and, when the equations are not known, represented by a neural network. A symmetry found in this way is a symmetry of the equations, which the observed attractor may or may not share. A very recent paper by Nikulchev\cite{nikulchev2027} addresses the blind detection of discrete symmetries in chaotic systems by means of sparse regression.

In this paper we show that recurrences alone suffice to find a linear symmetry that has not been specified in advance. The idea is to promote the transformation that enters a cross recurrence plot from a fixed choice to an unknown. No derivative of the series and no model of the dynamics are needed, and the answer is the symmetry of the attractor that was observed. Section~\ref{sec:def} defines generalized recurrences and a normalized measure of how well a linear map $g$ carries the trajectory onto itself. Section~\ref{sec:alg} describes a Metropolis search over the coefficients of $g$. Sections~\ref{sec:lorenz}, \ref{sec:duffing}, and~\ref{sec:halvorsen} apply it to chaotic time series of the Lorenz system, of the Duffing--Holmes oscillator, and of the Halvorsen system; the symmetry of the last one is of order three, and we also look for it in a linear mixture of the variables in which it is not apparent. Section~\ref{sec:stat} gives the statistics of about three hundred independent searches, and Sec.~\ref{sec:disc} discusses the scope and the limitations of the approach.

\section{Generalized recurrences}
\label{sec:def}

\begin{figure*}
\includegraphics[width=\textwidth]{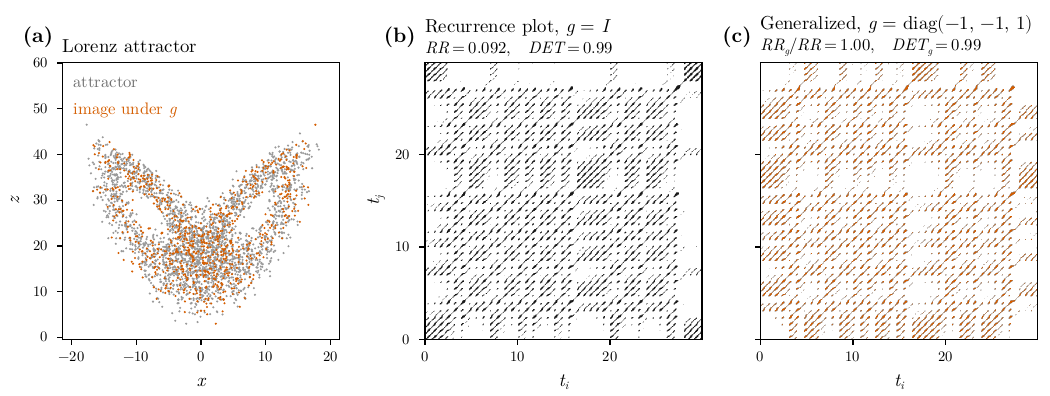}
\caption{Ordinary and generalized recurrence plots of the Lorenz attractor. (a) Attractor (gray) and its image under $g=\mathrm{diag}(-1,-1,1)$ (orange), projected on the $(x,z)$ plane. (b) Ordinary recurrence plot, $g=I$. (c) Generalized recurrence plot, Eq.~(\ref{eq:grp}), for $g=\mathrm{diag}(-1,-1,1)$. Both plots correspond to the first 600 samples of the series. The numbers above each plot are its recurrence rate, in (c) relative to the ordinary one, and its determinism.}
\label{fig:rplorenz}
\end{figure*}

Let $\bm{x}_i\in\mathbb{R}^d$, $i=1,\dots,N$, be the states of a trajectory sampled at uniform time intervals, and let $g$ be a $d\times d$ matrix. We define the generalized recurrence matrix
\begin{equation}
R^{g}_{ij}(\varepsilon)=\Theta\!\left(\varepsilon-\lVert\bm{x}_i-g\,\bm{x}_j\rVert\right),
\label{eq:grp}
\end{equation}
where $\Theta$ is the Heaviside function and $\varepsilon$ a threshold. $R^{g}_{ij}=1$ marks the pairs of instants at which the state $\bm{x}_i$ coincides, within $\varepsilon$, with the image of $\bm{x}_j$ under $g$. Equation~(\ref{eq:grp}) is the cross recurrence plot\cite{marwan2002} between the trajectory and its transformed copy, with $g$ regarded as a variable. For $g=I$ it is the ordinary recurrence plot,\cite{eckmann1987} and for $g=-I$ it marks the pairs of instants at which the trajectory is at the point reflection of a state that it occupies at another time, the kind of return that an antiperiodic orbit makes after every half period.\cite{marti2026apd} In three dimensions, $g=\mathrm{diag}(-1,-1,1)$ tests the symmetry of the Lorenz system, one of the involutions quantified from recurrences in Ref.~\onlinecite{marghoti2024}. Each matrix has its own pattern, which can be quantified like an ordinary recurrence plot:\cite{marwan2007} we use the recurrence rate $\RR_g$, the fraction of pairs with $R^{g}_{ij}=1$, and the determinism $\mathrm{DET}_g$, the fraction of those pairs that form diagonal lines. Examples are shown in Figs.~\ref{fig:rplorenz}, \ref{fig:rpduffing}, and~\ref{fig:rphalvorsen}.

The ordinary recurrence plot is symmetric under the exchange of $i$ and $j$. A generalized one need not be. If $g$ preserves distances, $\lVert\bm{x}_j-g\,\bm{x}_i\rVert=\lVert g^{-1}\bm{x}_j-\bm{x}_i\rVert$, so that exchanging the two indices gives the plot of the inverse map, $R^{g}_{ji}=R^{g^{-1}}_{ij}$. Only the plots of involutions, $g^{2}=I$, are symmetric about the main diagonal.

The link with symmetry is direct. If the attractor, with its natural measure, is invariant under an orthogonal map $g$, then a state is as likely to be close to the image of another state as to that state itself, and $\RR_g/\RR\to1$ for a long series, with $\RR$ the ordinary recurrence rate. If instead $g$ sends the attractor onto a different, conjugate attractor, the two sets do not overlap and $\RR_g/\RR\to0$. This ratio is the normalized cross-correlation sum\cite{kantz1994} with which Schneider and Grassberger\cite{schneider1997} tested, one by one, the elements of a known group. No time delay has to be specified: Eq.~(\ref{eq:grp}) compares all pairs of instants, and the delay at which a symmetric partner of a given state is visited, a fixed half period for an antiperiodic orbit or an irregular time for a chaotic one, is found by the matrix itself.

A symmetry of a dynamical system does more than map the attractor onto itself as a set of points: it maps solutions onto solutions. To use this, we compare pairs of states taken along the trajectory rather than isolated states. We write $\bm{z}_i=(\bm{x}_i,\bm{x}_{i+\tau})$ for the pair formed by two states separated by a fixed delay $\tau$ (Appendix~\ref{app:num}), without the states between them, and let $g$ act on each of the two, $g\bm{z}_i=(g\bm{x}_i,g\bm{x}_{i+\tau})$. For two sets of pairs of states, $A$ and $B$, we define a recurrence rate with a smooth threshold,
\begin{equation}
K_\varepsilon(A,B)=\Bigl\langle \exp\!\bigl(-\lVert\bm{a}-\bm{b}\rVert^{2}/2\varepsilon^{2}\bigr)\Bigr\rangle_{\bm{a}\in A,\;\bm{b}\in B},
\label{eq:kernel}
\end{equation}
where the average runs over all the combinations of an element $\bm{a}$ of $A$ with an element $\bm{b}$ of $B$, the norm is the Euclidean one in the $2d$ components of a pair, and the Gaussian replaces the step function of Eq.~(\ref{eq:grp}). The two sets that we compare are the pairs of states of the trajectory, $Z=\{\bm{z}_i\}$, and their images, $gZ=\{g\bm{z}_i\}$: $K_\varepsilon(Z,Z)$ is the smooth counterpart of the ordinary recurrence rate and $K_\varepsilon(Z,gZ)$ that of the generalized one. Requiring the two states of a pair to coincide amounts to counting the generalized recurrences that persist along a diagonal of $R^{g}$. From Eq.~(\ref{eq:kernel}) we build the quantity that the search minimizes,
\begin{equation}
E_\varepsilon(g)=1-\frac{K_\varepsilon(Z,gZ)}{\sqrt{K_\varepsilon(Z,Z)\,K_\varepsilon(gZ,gZ)}},
\label{eq:energy}
\end{equation}
which we call the energy of $g$. With the step function in place of the Gaussian and isolated states in place of pairs of states, $1-E_\varepsilon(g)$ is the ratio of the cross-correlation sum to the geometric mean of the two correlation sums used in Ref.~\onlinecite{schneider1997}. Three properties make $E_\varepsilon$ suitable. First, the Gaussian is a positive-definite kernel, so that by the Cauchy--Schwarz inequality $0\le E_\varepsilon\le1$, and $E_\varepsilon(g)=0$ only if the distribution of the pairs of states and that of their images coincide,\cite{gretton2007} that is, only if $g$ is a symmetry realized by the dynamics. Second, the denominator penalizes maps that collapse the trajectory onto a small, densely visited region, which would otherwise maximize the bare number of coincidences. Third, for an orthogonal $g$ the two factors in the denominator are equal and $E_\varepsilon=1-K_\varepsilon(Z,gZ)/K_\varepsilon(Z,Z)$, the smooth-threshold counterpart of $1-\RR_g/\RR$.

\section{Finding the symmetry}
\label{sec:alg}

The identity always satisfies $E_\varepsilon(I)=0$. The task is to find the other zeros of $E_\varepsilon$, if there are any, in the $d^{2}$-dimensional space of matrices, knowing only the time series. We do it in four steps.

\emph{(i) Metric.} The measured variables generally differ in amplitude and are correlated with one another, so that in the coordinates of the series a single resolution $\varepsilon$ does not weigh them alike and a symmetry need not be an orthogonal matrix. The first step of the algorithm removes both difficulties by a linear change of coordinates that is computed from the series itself and undone at the end. The series is expressed in whitened coordinates,\cite{kessy2018} $\bm{y}=\Sigma^{-1/2}\bm{x}$, where $\Sigma=\langle(\bm{x}-\langle\bm{x}\rangle)(\bm{x}-\langle\bm{x}\rangle)^{\mathsf T}\rangle$ is its covariance matrix, with $\langle\cdot\rangle$ the average over the series, and $\Sigma^{-1/2}$ the inverse of the symmetric square root of $\Sigma$: in these coordinates the components of the series are uncorrelated and have unit variance. The mean enters only through $\Sigma$ and is not subtracted from the series, so that $g$ acts about the origin of the measured coordinates. Whitening is only a change of metric, and it has two useful consequences. First, a symmetry of the natural measure leaves the covariance invariant, $g\Sigma g^{\mathsf T}=\Sigma$, so that in the new coordinates it is represented by an orthogonal matrix $\gt=\Sigma^{-1/2}g\,\Sigma^{1/2}$. We therefore add to the energy a term $\lambda\lVert\gt^{\mathsf T}\gt-I\rVert^{2}$ that favors orthogonal matrices without fixing any coefficient. Second, the search does not depend on the choice of observables: if the measured variables are replaced by independent linear combinations of them, the whitened series changes only by a rotation, to which the random start and the random moves described next are indifferent. The search is carried out on $\gt$, and the matrices reported below are given, unless stated otherwise, in the measured coordinates, $g=\Sigma^{1/2}\,\gt\,\Sigma^{-1/2}$.

\emph{(ii) Random start and random moves.} Each search starts from a matrix $\gt$ whose coefficients are independent Gaussian numbers of zero mean and unit variance. At every step a change is proposed, either a small random increment of all the coefficients or the multiplication of $\gt$ by a random rotation, occasionally combined with a reflection. The proposal is accepted with the Metropolis probability\cite{metropolis1953,hastings1970} $\min\{1,\exp(-\Delta H/T)\}$, where $H$ is the energy plus the orthogonality term. Here $T$ is not a physical temperature: it is a control parameter of the search that plays that role, as in simulated annealing,\cite{kirkpatrick1983} and sets how readily a move that increases $H$ is accepted. The energy is estimated at each step on a fresh window of the series, which is traversed cyclically.

\emph{(iii) Annealing of the resolution.} At a fine resolution $E_\varepsilon$ is close to one everywhere except in narrow wells around its zeros, and a random walk would rarely find them. We therefore start with a coarse resolution, for which the wells are wide, and reduce $\varepsilon$ gradually at fixed temperature; the temperature is then lowered\cite{kirkpatrick1983} and the search ends with a short quench at $T=0$.

\emph{(iv) Several chains.} If $h$ is a symmetry, then $E_\varepsilon(gh)=E_\varepsilon(g)$ for every $g$: the zeros of the energy are the elements of the symmetry group, the identity among them, and they are equivalent. Each chain therefore ends on one element chosen at random, and a single chain may well return the identity. We run several independent chains and collect the distinct matrices on which they converge. A matrix different from the identity is a symmetry, and the matrices found must multiply into one another, which is a test of the result. If every chain returns the identity, the attractor has no linear symmetry in the measured coordinates, with a confidence that grows with the number of chains (Sec.~\ref{sec:stat}).

The parameters of the search, which are the same for all the series analyzed below, are listed in Appendix~\ref{app:num}.

\section{The Lorenz attractor}
\label{sec:lorenz}

We first consider the Lorenz system,\cite{lorenz1963}
\begin{equation}
\dot x=\sigma(y-x),\qquad \dot y=x(\rho-z)-y,\qquad \dot z=xy-\beta z,
\label{eq:lorenz}
\end{equation}
with the classical parameters $\sigma=10$, $\rho=28$, and $\beta=8/3$. Everything in this section is obtained from a single file with $N=40\,001$ samples of $(x,y,z)$.

\begin{figure*}
\includegraphics[width=\textwidth]{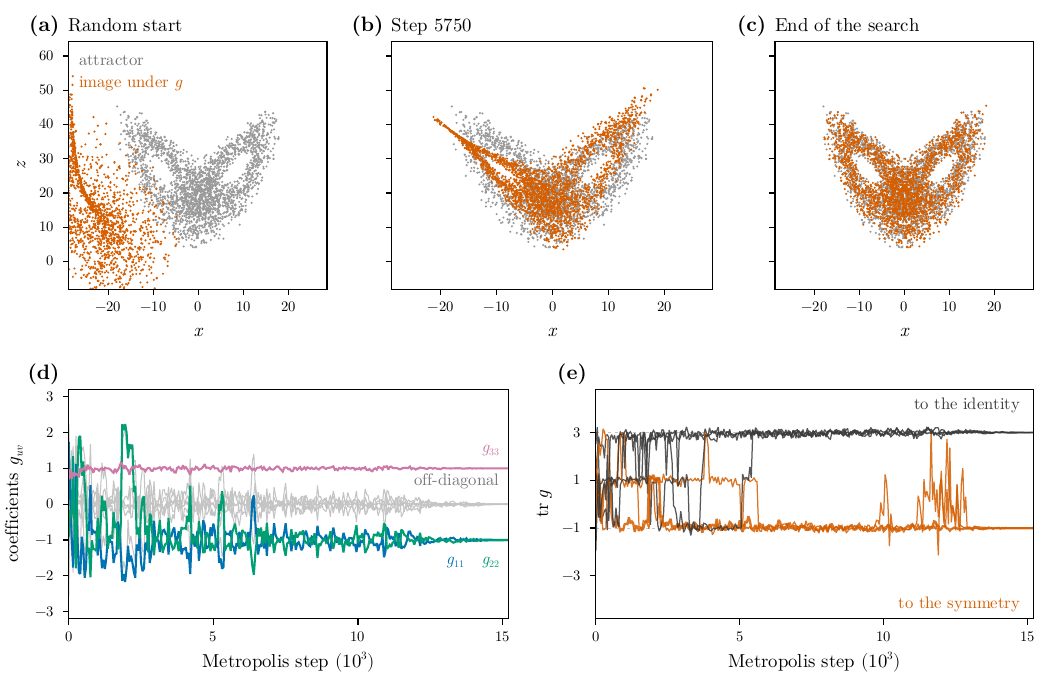}
\caption{Blind recovery of the symmetry of the Lorenz attractor. (a)--(c) Attractor (gray) and its image under the current matrix $g$ (orange), projected on the $(x,z)$ plane, at the random start, at an intermediate step, and at the end of one search. (d) The nine coefficients of $g$ along the same search, with the six off-diagonal ones in gray. (e) Trace of $g$ for the eight chains: three end at $\mathrm{tr}\,g=-1$, the symmetry $\mathrm{diag}(-1,-1,1)$, and five at $\mathrm{tr}\,g=3$, the identity.}
\label{fig:lorenz}
\end{figure*}

Figure~\ref{fig:rplorenz} shows what the two kinds of recurrence look like. The image of the attractor under $g=\mathrm{diag}(-1,-1,1)$ is the attractor itself, with the two wings exchanged [Fig.~\ref{fig:rplorenz}(a)]. The ordinary recurrence plot has the texture of short diagonal lines typical of a chaotic flow, together with the trivial line of identity $i=j$ [Fig.~\ref{fig:rplorenz}(b)]. The generalized plot has the same texture, the same density of points, $\RR_g/\RR=1.00$, and the same determinism [Fig.~\ref{fig:rplorenz}(c)], but the lines are elsewhere: a point $(i,j)$ now means that at time $t_i$ the trajectory is at the symmetric image of the place it occupied at time $t_j$, on the opposite wing. A matrix that is not a symmetry gives a different picture. For $g=-I$, which sends the attractor to negative values of $z$, the generalized plot is empty.

Figure~\ref{fig:rplorenz}(c) was computed with a matrix that we knew. Can it be found from the data alone? Figure~\ref{fig:lorenz} follows one search. The initial random matrix sends the attractor onto a distorted copy that bears no relation to the original [Fig.~\ref{fig:lorenz}(a)]. As the resolution is refined the image settles on the attractor, first roughly and then point by point [Figs.~\ref{fig:lorenz}(b) and~\ref{fig:lorenz}(c)], and the nine coefficients, which wander widely during the first part of the search, lock onto their final values [Fig.~\ref{fig:lorenz}(d)]. Of eight chains, three converge to
\begin{equation}
g=\begin{pmatrix}
-1.000 & \phantom{-}0.000 & \phantom{-}0.000\\
\phantom{-}0.000 & -1.001 & \phantom{-}0.000\\
\phantom{-}0.002 & -0.001 & \phantom{-}1.000
\end{pmatrix},
\label{eq:glorenz}
\end{equation}
the average of the three final matrices, and the other five converge to the identity [Fig.~\ref{fig:lorenz}(e)]. Equation~(\ref{eq:glorenz}) is the symmetry $(x,y,z)\mapsto(-x,-y,z)$ of Eqs.~(\ref{eq:lorenz}), recovered without any information about the system. In each of the three chains taken separately no coefficient differs from its exact value by more than $7\times10^{-3}$, and the generalized recurrence rate equals the ordinary one, $0.999\le\RR_g/\RR\le1.001$.

While the resolution is coarse the chains also visit approximate symmetries. The plateaus at $\mathrm{tr}\,g=1$ in Fig.~\ref{fig:lorenz}(e) are reflections of the $(x,y)$ plane that leave $z$ unchanged; they map the attractor onto itself only roughly, and the chains of the figure abandon them as $\varepsilon$ decreases. Not every chain does: in a larger sample about one in nine remains on such a reflection until the end, with an energy close to 0.8 that sets it apart from the chains that converge (Sec.~\ref{sec:stat}).

\section{The driven Duffing--Holmes oscillator}
\label{sec:duffing}

The second example is the periodically driven Duffing--Holmes oscillator,\cite{holmes1979,guckenheimer1983}
\begin{equation}
\ddot x+\delta\dot x-x+x^{3}=\gamma\cos\omega t,
\label{eq:duffing}
\end{equation}
with $\delta=0.3$ and $\omega=1.3$. Equation~(\ref{eq:duffing}) is invariant under $S:(x,\dot x,t)\mapsto(-x,-\dot x,t+T_d/2)$, with $T_d=2\pi/\omega$ the driving period.\cite{marti2026apd} We describe the state by the three-dimensional vector $\bm{x}=(x,\dot x,\cos\omega t)$, on which $S$ acts as the point reflection $g=-I$, because $\cos\omega t$ changes sign when $t$ advances by $T_d/2$. The system has no symmetry of the Lorenz type: reversing $x$ and $\dot x$ without the half-period shift is not a symmetry.

\begin{figure*}
\includegraphics[width=\textwidth]{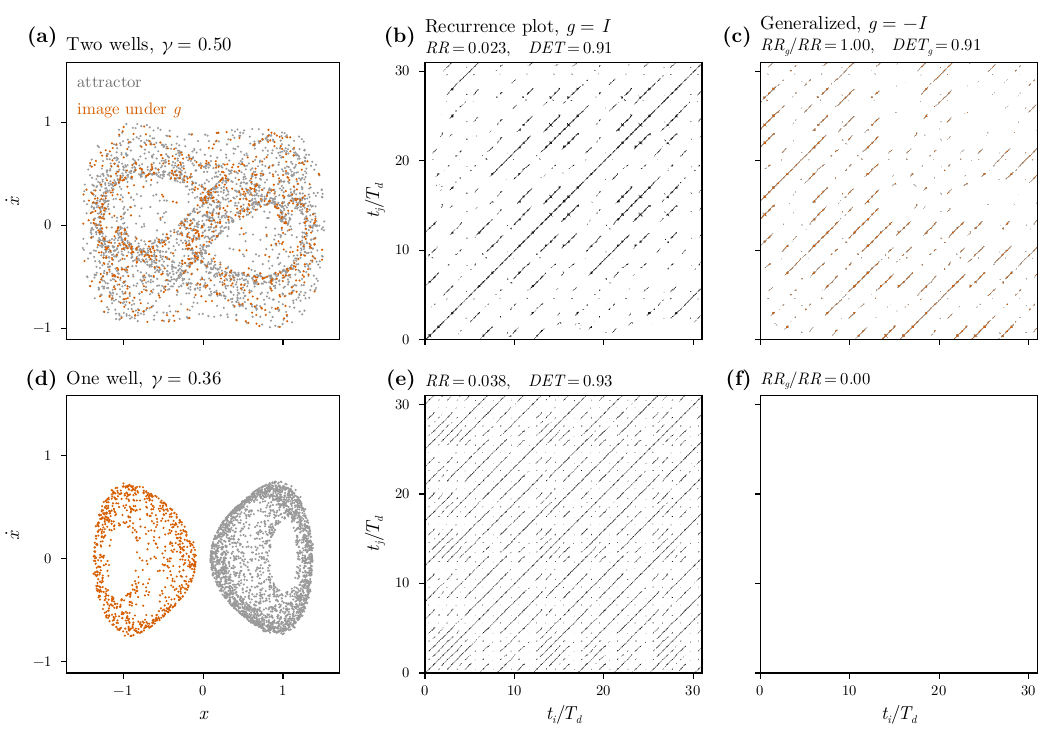}
\caption{Ordinary and generalized recurrence plots of the driven Duffing--Holmes oscillator in two chaotic regimes: (a)--(c) $\gamma=0.50$, where the motion visits both wells, and (d)--(f) $\gamma=0.36$, where it is confined to one. (a) and (d) Attractor (gray) and its image under $g=-I$ (orange), projected on the $(x,\dot x)$ plane. (b) and (e) Ordinary recurrence plots. (c) and (f) Generalized recurrence plots for $g=-I$. The plots correspond to the first 600 samples of each series, with time in units of the driving period $T_d$; numbers as in Fig.~\ref{fig:rplorenz}.}
\label{fig:rpduffing}
\end{figure*}

Figure~\ref{fig:rpduffing} compares two chaotic regimes. For $\gamma=0.50$ the motion visits both wells of the potential, the image of the attractor under $-I$ coincides with the attractor [Fig.~\ref{fig:rpduffing}(a)], and the generalized recurrence plot is as populated and as structured as the ordinary one, with $\RR_g/\RR=1.00$ and the same determinism [Figs.~\ref{fig:rpduffing}(b) and~\ref{fig:rpduffing}(c)]. For $\gamma=0.36$ the motion remains confined to one well: the attractor breaks the symmetry of Eq.~(\ref{eq:duffing}), its image is a different attractor in the other well [Fig.~\ref{fig:rpduffing}(d)], and the generalized plot is empty although the ordinary one is not [Figs.~\ref{fig:rpduffing}(e) and~\ref{fig:rpduffing}(f)].

\begin{figure*}
\includegraphics[width=\textwidth]{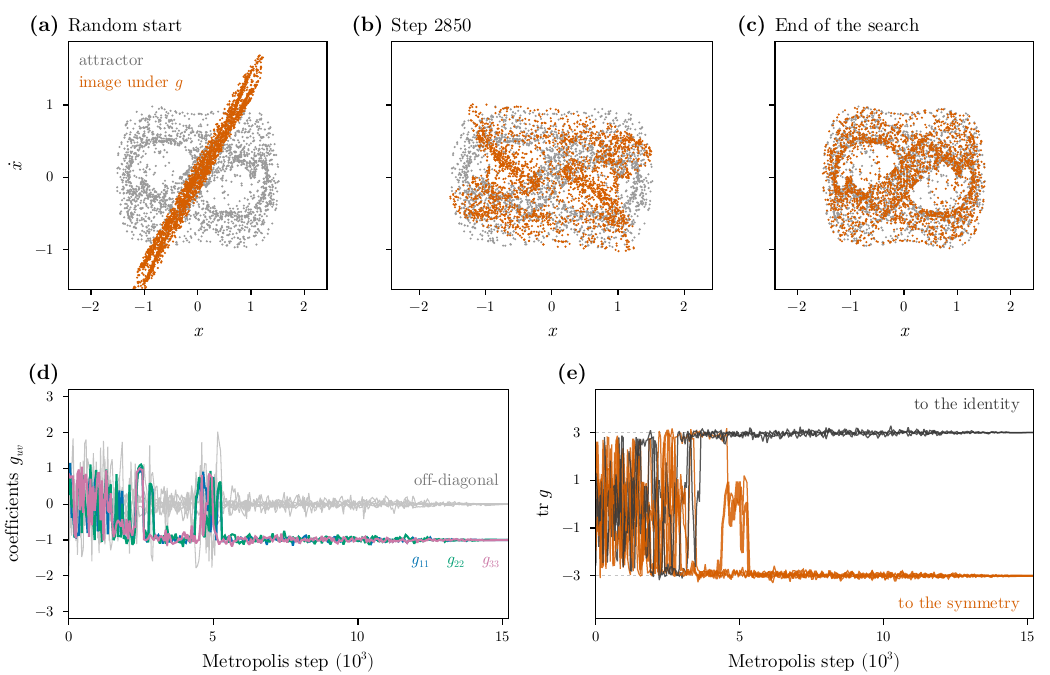}
\caption{Blind recovery of the symmetry of the driven Duffing--Holmes oscillator in its chaotic two-well regime ($\gamma=0.50$). Panels as in Fig.~\ref{fig:lorenz}, with the attractor projected on the $(x,\dot x)$ plane. (e) Five chains end at $\mathrm{tr}\,g=-3$, the point reflection $-I$, and three at $\mathrm{tr}\,g=3$, the identity.}
\label{fig:duffing}
\end{figure*}

Figure~\ref{fig:duffing} shows the blind search for the two-well series, again of $N=40\,001$ samples. Five of the eight chains converge to
\begin{equation}
g=\begin{pmatrix}
-1.000 & \phantom{-}0.001 & \phantom{-}0.000\\
\phantom{-}0.000 & -0.998 & \phantom{-}0.000\\
\phantom{-}0.000 & \phantom{-}0.001 & -1.000
\end{pmatrix},
\label{eq:gduffing}
\end{equation}
and three to the identity. The largest error of a coefficient in a single chain is $6\times10^{-3}$, and $\RR_g/\RR$ lies between 0.995 and 0.997. The algorithm thus identifies both ingredients of $S$ at once, the sign reversal of position and velocity and the half-period shift, the latter as the sign reversal of the third coordinate.

For the one-well series the same search returns the identity for six of the eight chains, while the other two do not converge, and no other matrix is found.

\section{The Halvorsen attractor}
\label{sec:halvorsen}

\begin{figure*}
\includegraphics[width=\textwidth]{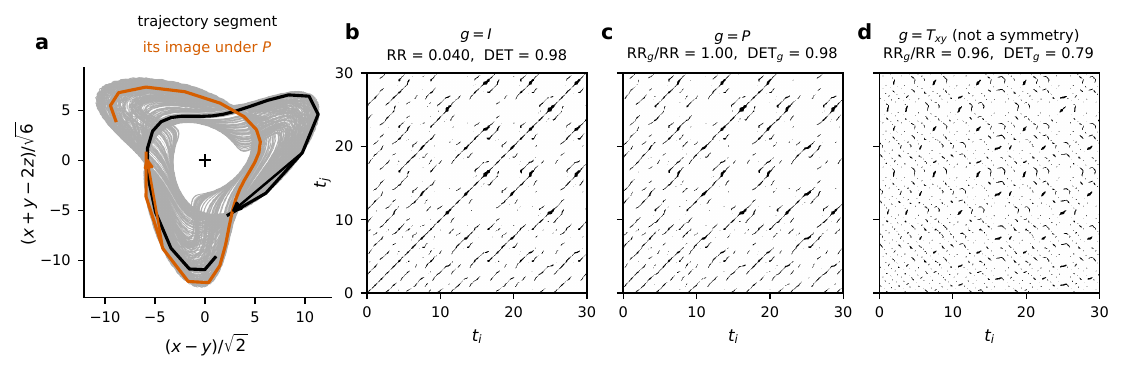}
\caption{Ordinary and generalized recurrence plots of the Halvorsen attractor. (a) Attractor (gray) seen along the symmetry axis $x=y=z$ (cross), with a segment of trajectory (black) and its image under the cyclic permutation $P$ (orange). (b) Ordinary recurrence plot. (c) Generalized recurrence plot for $g=P$; it is not symmetric about the main diagonal, and its reflection about it is the plot for $P^{2}$. (d) Generalized recurrence plot for the transposition $T_{xy}:(x,y,z)\mapsto(y,x,z)$, which is not a symmetry. The plots correspond to the first 600 samples of the series; numbers as in Fig.~\ref{fig:rplorenz}.}
\label{fig:rphalvorsen}
\end{figure*}

The symmetries of the two previous examples are involutions represented by diagonal matrices. The third example has a symmetry of order three that mixes the coordinates. The system proposed by Halvorsen,\cite{sprott2010}
\begin{equation}
\begin{aligned}
\dot x&=-ax-4y-4z-y^{2},\\
\dot y&=-ay-4z-4x-z^{2},\\
\dot z&=-az-4x-4y-x^{2},
\end{aligned}
\label{eq:halvorsen}
\end{equation}
is unchanged by the cyclic permutation of its variables, $(x,y,z)\mapsto(y,z,x)$, represented by the matrix
\begin{equation}
P=\begin{pmatrix}
0&1&0\\
0&0&1\\
1&0&0
\end{pmatrix}.
\label{eq:P}
\end{equation}
$P$ is the rotation by $2\pi/3$ about the line $x=y=z$. It generates the cyclic group $C_3=\{I,P,P^{2}\}$, where $P^{2}=P^{-1}=P^{\mathsf T}$ is the rotation in the opposite sense: there are now two nontrivial matrices to be found, and neither is diagonal. The symmetry axis is an invariant line of the flow. We take $a=1.27$, for which the motion is chaotic, with largest Lyapunov exponent $\lambda\simeq0.79$, and the attractor is a three-lobed band that winds around the axis without touching it [Fig.~\ref{fig:rphalvorsen}(a)]. As before, all that the algorithm reads is a file with $N=40\,001$ samples of $(x,y,z)$.

\subsection{Recurrences for an element of order three}

Figure~\ref{fig:rphalvorsen}(a) shows the attractor seen along its axis, together with a short segment of trajectory and the image of the segment under $P$, which lies on the attractor one third of a turn away. The generalized recurrence plot for $P$ has the same recurrence rate and the same determinism as the ordinary plot, $\RR_g/\RR=1.00$ and $\mathrm{DET}_g=\mathrm{DET}=0.98$ [Figs.~\ref{fig:rphalvorsen}(b) and~\ref{fig:rphalvorsen}(c)]. Unlike the plots of Figs.~\ref{fig:rplorenz} and~\ref{fig:rpduffing}, it is not symmetric about the main diagonal, because $P$ is not an involution: its mirror image about the diagonal is the plot for $P^{2}$ (Sec.~\ref{sec:def}).

Figure~\ref{fig:rphalvorsen}(d) is the plot for the transposition $T_{xy}:(x,y,z)\mapsto(y,x,z)$, the reflection in the plane $x=y$, which is not a symmetry of Eqs.~(\ref{eq:halvorsen}). It is almost as dense as the other two, $\RR_g/\RR=0.96$: as a set of points, the three-lobed band is nearly invariant under the reflection. Its texture, however, is different. The diagonal lines are replaced by short marks perpendicular to the main diagonal, which appear when two pieces of trajectory cross the same region in opposite senses;\cite{marwan2007} the determinism falls to $0.79$, and the longest diagonal line from more than 200 samples to 17. The reflection reverses the sense in which the trajectory circulates around the axis: it maps the attractor roughly onto itself as a set of points, but it does not map trajectories onto trajectories. The energy of Eq.~(\ref{eq:energy}), which compares pairs of states, makes the difference quantitative: $E=0.98$ for $T_{xy}$, against $E=0.00\pm0.01$ for $P$ and for $P^{2}$ in six realizations of the series.

\begin{figure*}
\includegraphics[width=\textwidth]{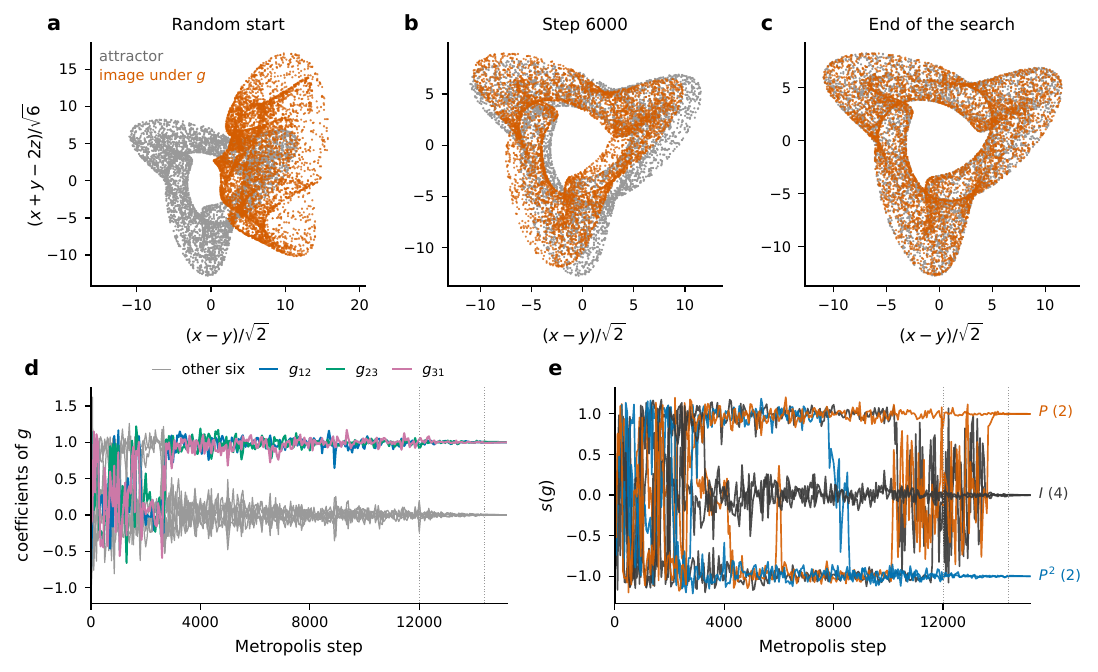}
\caption{Blind recovery of the symmetries of the Halvorsen attractor. (a)--(c) Attractor (gray) and its image under the current matrix $g$ (orange), seen along the axis $x=y=z$, at the random start, after 6000 steps, and at the end of one search. (d) The nine coefficients of $g$ along the same search; the three that equal one in $P$ are in color. (e) The quantity $s(g)$ of Eq.~(\ref{eq:sg}) for the eight chains: two end at $s=1$, the rotation $P$, two at $s=-1$, the inverse rotation $P^{2}$, and four at $s=0$, the identity. The dotted lines mark the end of the refinement of the resolution and the beginning of the final quench.}
\label{fig:halvorsen}
\end{figure*}

\subsection{Blind search}

Figure~\ref{fig:halvorsen} shows the blind search, with the same parameters as in the previous sections. The random initial matrix sends the attractor far from itself [Fig.~\ref{fig:halvorsen}(a)]. After about 3000 steps the image has the right shape and orientation, with $g_{12}$, $g_{23}$, and $g_{31}$ fluctuating around one and the other six coefficients around zero, and the fluctuations shrink as the resolution is refined, until image and attractor coincide [Figs.~\ref{fig:halvorsen}(b)--\ref{fig:halvorsen}(d)]. The trace of $g$, which labels the chains in Figs.~\ref{fig:lorenz} and~\ref{fig:duffing}, does not distinguish $P$ from $P^{2}$, both of trace zero. We follow instead
\begin{equation}
s(g)=\tfrac{1}{3}\left(g_{12}+g_{23}+g_{31}-g_{21}-g_{32}-g_{13}\right),
\label{eq:sg}
\end{equation}
built from the antisymmetric part of $g$, which equals $1$ for $P$, $-1$ for $P^{2}$, and $0$ for the identity. While the resolution is coarse every chain moves among the neighborhoods of two or of all three of these matrices, and when the resolution becomes fine each chain locks onto one of them [Fig.~\ref{fig:halvorsen}(e)]. Of the eight chains of the figure, two end at $P$, two at $P^{2}$, and four at the identity. The averages of the final matrices of the first two groups are
\begin{equation}
\begin{aligned}
g_{P}&=\begin{pmatrix}
\phantom{-}0.000 & \phantom{-}0.999 & \phantom{-}0.000\\
\phantom{-}0.000 & -0.001 & \phantom{-}1.000\\
\phantom{-}0.999 & \phantom{-}0.000 & \phantom{-}0.001
\end{pmatrix},\\
g_{P^{2}}&=\begin{pmatrix}
\phantom{-}0.000 & -0.001 & \phantom{-}1.001\\
\phantom{-}1.000 & -0.001 & \phantom{-}0.000\\
\phantom{-}0.001 & \phantom{-}0.999 & \phantom{-}0.000
\end{pmatrix}.
\end{aligned}
\label{eq:ghalvorsen}
\end{equation}
In each of the four chains taken separately the largest error of a coefficient is $2\times10^{-3}$, and $0.999\le\RR_g/\RR\le1.002$.

The matrices returned by different chains can be checked against one another, because they must form a group. They do. The product of the two matrices of Eq.~(\ref{eq:ghalvorsen}) differs from the identity by less than $2\times10^{-3}$ in every coefficient, the square of each differs from the other by less than $3\times10^{-3}$, and the cube of each differs from the identity by $3\times10^{-3}$ at most. The eigenvalues of $g_P$ are $1$ and $\exp(\pm i\theta)$ with $\theta=119.99^{\circ}$, within $2\times10^{-3}$ of the unit circle, and its eigenvector of eigenvalue $1$ is $(0.5771,0.5775,0.5774)$, the direction of the line $x=y=z$. The series alone thus tells that the attractor has a threefold rotational symmetry, and gives the axis and the two rotations.

\subsection{Observables that hide the symmetry}
\label{sec:mixed}

\begin{figure*}
\includegraphics[width=\textwidth]{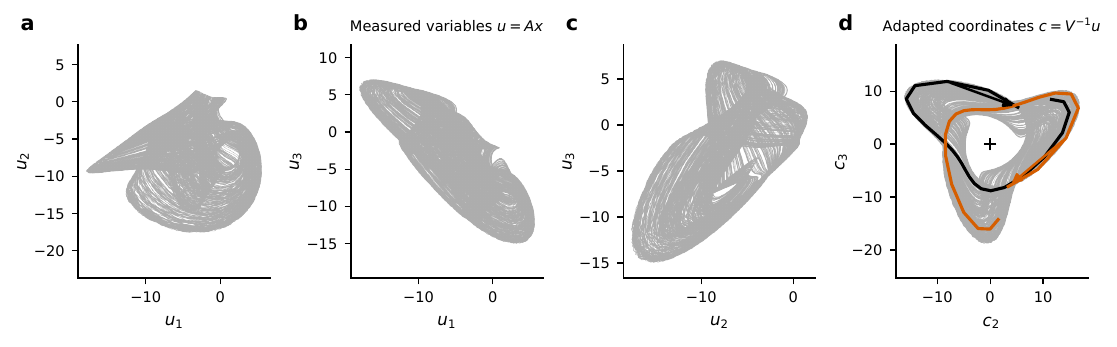}
\caption{A symmetry hidden by the observables. (a)--(c) Projections on the coordinate planes of the Halvorsen series recorded through the linear mixture $\bm{u}=A\bm{x}$ of Eq.~(\ref{eq:mixing}). (d) The same series in the coordinates $\bm{c}=V^{-1}\bm{u}$ built from the eigenvectors of the matrix $g_1$ returned by the blind search, Eq.~(\ref{eq:gmixed}), projected on the invariant plane of $g_1$; the cross marks its invariant axis. A segment of trajectory (black) is shown with its image under $g_1$ (orange).}
\label{fig:mixed}
\end{figure*}

In the three examples above the measured variables are adapted to the symmetry, which acts on them by permutations and changes of sign. A symmetry of this kind could also be found by exhaustion. There are only 47 nontrivial signed permutations of three coordinates, and for the Halvorsen series the energy singles out two of them, $P$ and $P^{2}$, with $|E|<0.01$ against $E\ge0.98$ for the other 45. The situation changes when the observables are not adapted. Suppose that the three variables are recorded through an instrument that mixes them, $\bm{u}=A\bm{x}$, with, for instance,
\begin{equation}
A=\begin{pmatrix}
\phantom{-}1 & 0.5 & -0.3\\
\phantom{-}0.2 & 1 & \phantom{-}0.6\\
-0.4 & 0.3 & \phantom{-}1
\end{pmatrix}.
\label{eq:mixing}
\end{equation}
The symmetry is still there, but it is now represented by $APA^{-1}$ and $AP^{2}A^{-1}$, dense matrices that are not orthogonal and cannot be guessed. The components of $\bm{u}$ have different variances and are correlated, none of the projections of the series on the coordinate planes suggests a threefold symmetry [Figs.~\ref{fig:mixed}(a)--\ref{fig:mixed}(c)], and none of the 47 signed permutations passes the test: all of them have $E\ge0.98$.

The search is indifferent to the change of observables (Sec.~\ref{sec:alg}). Applied to the mixed series with the same parameters, sixteen chains return the identity six times and, four and six times, respectively, the matrices
\begin{equation}
\begin{aligned}
g_{1}&=\begin{pmatrix}
-0.986 & \phantom{-}1.746 & -0.841\\
\phantom{-}1.871 & -1.470 & \phantom{-}2.446\\
\phantom{-}2.455 & -2.366 & \phantom{-}2.457
\end{pmatrix},\\
g_{2}&=\begin{pmatrix}
\phantom{-}2.173 & -2.298 & \phantom{-}3.032\\
\phantom{-}1.409 & -0.358 & \phantom{-}0.839\\
-0.816 & \phantom{-}1.952 & -1.815
\end{pmatrix},
\end{aligned}
\label{eq:gmixed}
\end{equation}
averaged over the chains. They agree with $APA^{-1}$ and $AP^{2}A^{-1}$ within $4\times10^{-3}$ and $8\times10^{-3}$; in single chains the largest error is $1.5\times10^{-2}$, for coefficients as large as 3.

Nothing in Eq.~(\ref{eq:gmixed}) looks like a symmetry, but the matrices can be examined. Their eigenvalues are $1$ and $\exp(\pm i\theta)$ with $\theta=119.98^{\circ}$ and $119.99^{\circ}$, within $10^{-3}$ of the unit circle; each is the square of the other and their product is the identity within $3\times10^{-3}$; and they share the eigenvector of eigenvalue $1$, which lies within $0.1^{\circ}$ of the image of the line $x=y=z$ under $A$. The matrix found also provides coordinates adapted to the symmetry. Let the columns of $V$ be that eigenvector and the real and imaginary parts of a complex eigenvector of $g_1$. In the coordinates $\bm{c}=V^{-1}\bm{u}$ the matrix $g_1$ is a rotation by $\theta$ about the first axis, and the projection of the series on the other two displays the three lobes of the attractor [Fig.~\ref{fig:mixed}(d)]. The threefold symmetry, its axis, and the view of Fig.~\ref{fig:rphalvorsen}(a) are thus recovered from three mixed signals, without knowledge of the equations or of the mixing matrix.

\section{Reliability and precision}
\label{sec:stat}

A chain is a random process, and the batches of eight chains of Figs.~\ref{fig:lorenz}, \ref{fig:duffing}, and~\ref{fig:halvorsen} are single realizations of it. To measure how often the search succeeds and how precise it is, we repeated it on independent realizations of each series, obtained from different initial conditions, and with different seeds of the random number generator: eight batches of eight chains for the Lorenz series and for the two-well Duffing series, five batches of eight for the one-well Duffing series, and eight batches of sixteen for the Halvorsen series, 296 chains in all (Appendix~\ref{app:num}). Table~\ref{tab:results} collects the outcomes.

\begin{table}
\caption{Outcome of $n$ independent chains run on several realizations of each series: number of chains that end at the identity, at a nontrivial symmetry [$\mathrm{diag}(-1,-1,1)$ for the Lorenz system, $-I$ for the Duffing--Holmes oscillator, and $P$ or $P^{2}$ for the Halvorsen system, found by 36 and 35 chains], that do not converge, or that converge to any other matrix; and median and maximum, over the chains that find a symmetry, of the largest error of a coefficient of $g$.}
\label{tab:results}
\begin{ruledtabular}
\begin{tabular}{lccccccc}
 & & & & & & \multicolumn{2}{c}{Error ($10^{-3}$)}\\
Series & $n$ & $I$ & Sym. & None & Other & Med. & Max.\\
\hline
Lorenz & 64 & 25 & 32 & 7 & 0 & 8 & 18\\
Duffing, two wells & 64 & 38 & 26 & 0 & 0 & 6 & 14\\
Duffing, one well & 40 & 33 & 0 & 7 & 0 & --- & ---\\
Halvorsen & 128 & 52 & 71 & 5 & 0 & 3 & 7\\
\end{tabular}
\end{ruledtabular}
\end{table}

\emph{No spurious symmetries.} In about three hundred chains, none converged to a matrix that is neither the identity nor a symmetry of the attractor. In particular, the chains run on the symmetry-broken attractor returned the identity or nothing.

\emph{Detection.} Each of the 24 batches run on a symmetric attractor found the symmetry, and each of the eight Halvorsen batches found both $P$ and $P^{2}$. A chain ends on a nontrivial symmetry with probability $0.50$ for the Lorenz series, $0.41$ for the two-well Duffing series, and $0.55$ for the Halvorsen series. With these rates a batch of eight chains fails to find any with probability $0.4\%$, $1.5\%$, and $0.2\%$, respectively, and a batch of sixteen with probability below $0.03\%$. Failures of this kind do occur: in an additional test with Lorenz series four times longer, one of eight batches of eight chains returned only the identity. We therefore recommend batches of sixteen chains or more.

\emph{Chains that do not converge.} A chain is discarded if it ends with an energy above the threshold of $0.25$. In the Lorenz series such chains remain on the reflections of the $(x,y)$ plane mentioned in Sec.~\ref{sec:lorenz}, with $0.80\le E\le0.83$; in the Halvorsen series, on reflections that lie, in most cases, close to the transpositions, with $E\ge0.86$; and in the one-well Duffing series, where there is no symmetry to be found, they end with $E=1.00$. The chains that converge end with $|E|\le0.019$, so that the two groups are well separated and the threshold is not critical.

\emph{Precision.} In the chains that find a symmetry, the largest error of a coefficient has a median of $8\times10^{-3}$, $6\times10^{-3}$, and $3\times10^{-3}$ for the Lorenz, Duffing, and Halvorsen series, and it never exceeds $2\times10^{-2}$. The origin of the error is not the same in the three cases. For the Lorenz attractor the largest errors are in $g_{31}$ and are set by the series, not by the chain: over a finite time the trajectory does not spend exactly the same time on the two wings, and the mean of $g_{31}$ over the chains of a realization follows this imbalance (correlation coefficient $-0.95$ over six realizations). Averaging chains does not remove this bias, and a longer series reduces it: with series four times longer the largest error of a chain decreases from $1.8\times10^{-2}$ to $1.1\times10^{-2}$. For the Duffing series the error is the noise of each chain, and it averages out, down to $2\times10^{-3}$ in the mean of the 26 matrices. The matrices of the Halvorsen series are the most precisely recovered of all.

\section{Discussion}
\label{sec:disc}

\emph{What is detected.} The search finds the symmetries of the observed motion, not those of the equations. This is the relevant information when one wants to know whether a chaotic attractor is symmetric or one of a conjugate pair,\cite{chossat1988,melbourne1993} and the two Duffing series, generated by the same equation, show that the algorithm tells the two situations apart. For a chaotic series the symmetry is statistical: no state is the exact image of another, but the trajectory and its image have the same distribution.

\emph{The identity.} The identity is always a solution, so a chain that returns it carries no information by itself. What matters is the set of matrices returned by all the chains. The minima of the energy are equivalent, and neither the random start nor the proposed moves prefer one of them, so that a chain that converges should end on each element of the group with similar probability. Table~\ref{tab:results} supports this: in the twofold examples about half of the converged chains end at the nontrivial element, and the two rotations of the Halvorsen attractor are found equally often. In the threefold case the identity is somewhat more frequent than each rotation. The excess is modest, and we have not identified its origin; in particular, the chains that end at the identity do not have lower final energies than those that end at the rotations. In practice every element is found by a sizable fraction of the chains. A larger group will require more chains, although the search does not have to return all its elements: a set of generators is enough, and the rest follows by multiplication.

\emph{Why pairs of states.} Comparing isolated states is not enough. In preliminary tests with single states the search for the Duffing series was trapped by matrices that exchange $x$ and $\cos\omega t$, two coordinates whose distributions happen to be similar, although such an exchange does not map solutions onto solutions. The matrix $\mathrm{diag}(-1,-1,1)$ gives another example in the two-well series: it produces half as many coincidences as the identity, $\RR_g/\RR=0.52$, but they do not last, with $\mathrm{DET}_g=0.48$ against 0.91 for the ordinary plot, and its energy is $E=1.00$. The clearest case is the reflection $T_{xy}$ of the Halvorsen attractor, which is not a symmetry of Eqs.~(\ref{eq:halvorsen}). A criterion based on isolated states would nearly accept it, because it keeps $96\%$ of their recurrences. The energy, which compares pairs of states, rejects it, with $E=0.98$, because the reflection reverses the sense of the motion [Fig.~\ref{fig:rphalvorsen}(d)]. Reflections of this kind are also where the few chains that fail to converge end (Sec.~\ref{sec:stat}). A related limitation is that a set of points cannot distinguish a symmetry of the flow from a time-reversing symmetry,\cite{lamb1998} whereas an ordered pair of states and its time-reversed image are different objects. The matrix that the search returns is itself information that inspection of the signals does not give: its eigenvalues, which do not depend on the choice of observables, tell the kind of symmetry, a rotation of order two or three or an inversion, and its eigenvectors give the symmetry axis and a set of adapted coordinates.

\emph{Limitations.} The method looks for linear maps in the coordinates in which the series is given; a symmetry that is nonlinear in those coordinates, or that leaves fixed a point other than the origin, is not found. It needs as many independent observables as the state has components. A scalar signal embedded with delays poses a different problem, because the embedding may change the way in which the symmetry acts or fail to represent it, and we have not addressed it. The series must be long enough for the attractor and its image to be sampled comparably: if the trajectory switches only rarely between symmetry-related regions of phase space, the two are sampled unequally and the energy of the symmetry does not vanish. The bias of $g_{31}$ in the Lorenz series (Sec.~\ref{sec:stat}) is a mild form of this effect, which belongs to the series and which neither more chains nor more steps can remove. Finally, the series analyzed here are long and free of noise; the effect of measurement noise and of shorter series remains to be studied.

\emph{Relation to other approaches.} Detectives\cite{barany1993} decide which subgroup of a known group leaves an attractor invariant, and the cross-correlation sums of Ref.~\onlinecite{schneider1997} and the optimal-transport distances of Refs.~\onlinecite{cisternas2025,ghanem2025} answer the same question for a given group or list of candidates; the recurrence-based studies of Refs.~\onlinecite{girault2015,marghoti2024} also start from a given transformation. Here the group itself is the unknown. Detectives are, moreover, averages of observables over the attractor, and therefore functions of the distribution of states, as are the cross-correlation sum, the transport distance, the recurrence rate of isolated states, and any other comparison of sets of points. Figure~\ref{fig:rphalvorsen}(d) shows that this distribution can be nearly invariant under a map that is not a symmetry of the dynamics. The equivariance search of Ref.~\onlinecite{calvobarles2025}, which recovered among others the six linear symmetries of the cyclically symmetric system of Thomas, does not need the group either, but it tests the vector field: it requires the time derivatives of the trajectory and, without the equations, a model of the field, and it returns the symmetries of the equations. The two Duffing series analyzed here obey equations with the same symmetry, which only one of the two attractors realizes. Equation~(\ref{eq:energy}) is a normalized version of the kernel statistics used to test whether two samples come from the same distribution,\cite{gretton2007} applied to the pairs of states of a trajectory and their images, and it can be read entirely in terms of recurrences.

\section{Conclusions}

We have shown that the symmetry of a chaotic attractor can be recovered from a time series without specifying it in advance. The ingredients are a generalized recurrence, in which a state is compared with the linear image of another, a normalized measure of the overlap between pairs of states of the trajectory and their images, and a Metropolis search over the coefficients of the map with a gradually refined resolution. Starting from random matrices, the search recovers the twofold symmetries of the Lorenz system and of the driven Duffing--Holmes oscillator, and the two threefold rotations of the Halvorsen attractor, the latter also from linearly mixed observables, with errors that are typically below $10^{-2}$. It produced no spurious symmetry in any of the searches, and it reports no symmetry for the chaotic attractor that breaks the symmetry of its equation. Natural next steps are larger and non-Abelian groups, discrete-time maps, noisy and scalar signals, and experimental recordings, where the symmetry is not known beforehand.

\begin{acknowledgments}
A.C.M. acknowledges financial support from Project CSIC I+D \emph{Predictabilidad, caos, regularidad y simetr\'{\i}as en sistemas f\'{\i}sicos no lineales} (No.~22520240100022UD), funded by CSIC--UdelaR. E.D.L. acknowledges support from the Brazilian agencies CNPq (No.~304398/2023-3) and FAPESP (No.~2021/09519-5, No.~2025/27957-0, and No.~2026/00770-0).
\end{acknowledgments}

\section*{Author Declarations}
\subsection*{Conflict of Interest}
The authors have no conflicts to disclose.

\section*{Data Availability}
The data that support the findings of this study were generated by simulation and analysis codes developed by the authors and are available from the corresponding author upon reasonable request.

\appendix

\section{Numerical methods}
\label{app:num}

The equations were integrated with the DynamicalSystems.jl library,\cite{datseris2018} with a ninth-order Runge--Kutta method and absolute and relative tolerances of $10^{-9}$. Each series has $N=40\,001$ samples taken after a transient, with sampling step $\Delta t=0.05$ for the Lorenz and Halvorsen systems and $\Delta t=0.25$ for the Duffing--Holmes oscillator. The Lorenz series of Figs.~\ref{fig:rplorenz} and~\ref{fig:lorenz} starts from $(x,y,z)=(1,1,20)$, and its first 50 time units are discarded. The two Duffing--Holmes series of Figs.~\ref{fig:rpduffing} and~\ref{fig:duffing} start from $(x,\dot x)=(0.25,0.21)$ at $t=0$, and their first 621 driving periods are discarded. The Halvorsen series of Figs.~\ref{fig:rphalvorsen}--\ref{fig:mixed} starts from $(x,y,z)=(-5,0,0)$, and its first 100 time units are discarded.

The parameters of the search are the same for all series. The delay $\tau$ between the two states of a pair is the first lag at which the autocorrelation of the series, averaged over its components in centered whitened coordinates, falls below one half; it is computed once for each series and kept fixed. The combinations of two pairs of states that are closer in time than $100\,\tau$ are excluded from all averages,\cite{theiler1986} so that the energy compares distributions rather than temporal neighbors. In whitened coordinates the resolution decreases geometrically from $\varepsilon=1.5$ to $\varepsilon=0.15$ in 40 stages of 300 Metropolis steps at temperature $T=0.06$; the temperature is then lowered to $T=0.003$ in 8 further stages, and 800 steps at $T=0$ complete the search. The weight of the orthogonality term is $\lambda=5/d$. At each step the energy is estimated with 200 pairs of states against a fixed reference set of 1000. A chain is taken as converged if its final energy, measured on independent samples, is below 0.25. Converged chains are grouped by their final matrices, which in all the cases reported here lie close to the identity or to a symmetry: within a Frobenius distance of 0.3 in whitened coordinates for the Lorenz and Duffing--Holmes series, and within 0.15 in every coefficient for the Halvorsen series. One chain takes between one and two minutes on a single processor core.

The recurrence plots of Figs.~\ref{fig:rplorenz}, \ref{fig:rpduffing}, and~\ref{fig:rphalvorsen} use the Euclidean norm in the original coordinates and the threshold $\varepsilon=0.08L$, with $L$ the diagonal of the box that contains the attractor. The ratio $\RR_g/\RR$ is computed with 3000 states drawn at random from the whole series, and $\RR$ and DET with its first 5000 samples, counting diagonal lines of at least two points; in all cases the pairs of instants closer in time than $100\,\tau$ are excluded.

For the statistics of Sec.~\ref{sec:stat} each system was integrated from six initial conditions (four for the one-well Duffing series): the one used in the previous sections, except for the Lorenz system, for which it was $(1,1,1)$, and others drawn at random. A batch of chains was run on each realization, and two more batches, with different seeds, on the first one (one more for the one-well series). The realizations of the Lorenz and Duffing--Holmes systems used there were integrated with an eighth-order Runge--Kutta method and the same tolerances, after transients of 100 and 3000 time units, respectively; changing the tolerance between $10^{-4}$ and $10^{-12}$ has no more effect on the energy of the symmetry than changing the realization.

\bibliography{symmetry_recurrences}

\begin{thebibliography}{33}%
\makeatletter
\providecommand \@ifxundefined [1]{%
 \@ifx{#1\undefined}
}%
\providecommand \@ifnum [1]{%
 \ifnum #1\expandafter \@firstoftwo
 \else \expandafter \@secondoftwo
 \fi
}%
\providecommand \@ifx [1]{%
 \ifx #1\expandafter \@firstoftwo
 \else \expandafter \@secondoftwo
 \fi
}%
\providecommand \natexlab [1]{#1}%
\providecommand \enquote  [1]{``#1''}%
\providecommand \bibnamefont  [1]{#1}%
\providecommand \bibfnamefont [1]{#1}%
\providecommand \citenamefont [1]{#1}%
\providecommand \href@noop [0]{\@secondoftwo}%
\providecommand \href [0]{\begingroup \@sanitize@url \@href}%
\providecommand \@href[1]{\@@startlink{#1}\@@href}%
\providecommand \@@href[1]{\endgroup#1\@@endlink}%
\providecommand \@sanitize@url [0]{\catcode `\\12\catcode `\$12\catcode
  `\&12\catcode `\#12\catcode `\^12\catcode `\_12\catcode `\%12\relax}%
\providecommand \@@startlink[1]{}%
\providecommand \@@endlink[0]{}%
\providecommand \url  [0]{\begingroup\@sanitize@url \@url }%
\providecommand \@url [1]{\endgroup\@href {#1}{\urlprefix }}%
\providecommand \urlprefix  [0]{URL }%
\providecommand \Eprint [0]{\href }%
\providecommand \doibase [0]{https://doi.org/}%
\providecommand \selectlanguage [0]{\@gobble}%
\providecommand \bibinfo  [0]{\@secondoftwo}%
\providecommand \bibfield  [0]{\@secondoftwo}%
\providecommand \translation [1]{[#1]}%
\providecommand \BibitemOpen [0]{}%
\providecommand \bibitemStop [0]{}%
\providecommand \bibitemNoStop [0]{.\EOS\space}%
\providecommand \EOS [0]{\spacefactor3000\relax}%
\providecommand \BibitemShut  [1]{\csname bibitem#1\endcsname}%
\let\auto@bib@innerbib\@empty
\bibitem [{\citenamefont {Lorenz}(1963)}]{lorenz1963}%
  \BibitemOpen
  \bibfield  {author} {\bibinfo {author} {\bibfnamefont {E.~N.}\ \bibnamefont
  {Lorenz}},\ }\bibfield  {title} {\enquote {\bibinfo {title} {Deterministic
  nonperiodic flow},}\ }\href@noop {} {\bibfield  {journal} {\bibinfo
  {journal} {J. Atmos. Sci.}\ }\textbf {\bibinfo {volume} {20}},\ \bibinfo
  {pages} {130} (\bibinfo {year} {1963})}\BibitemShut {NoStop}%
\bibitem [{\citenamefont {Gilmore}\ and\ \citenamefont
  {Letellier}(2007)}]{gilmore2007}%
  \BibitemOpen
  \bibfield  {author} {\bibinfo {author} {\bibfnamefont {R.}~\bibnamefont
  {Gilmore}}\ and\ \bibinfo {author} {\bibfnamefont {C.}~\bibnamefont
  {Letellier}},\ }\href@noop {} {\emph {\bibinfo {title} {The Symmetry of
  Chaos}}}\ (\bibinfo  {publisher} {Oxford University Press},\ \bibinfo
  {address} {New York},\ \bibinfo {year} {2007})\BibitemShut {NoStop}%
\bibitem [{\citenamefont {Holmes}(1979)}]{holmes1979}%
  \BibitemOpen
  \bibfield  {author} {\bibinfo {author} {\bibfnamefont {P.}~\bibnamefont
  {Holmes}},\ }\bibfield  {title} {\enquote {\bibinfo {title} {A nonlinear
  oscillator with a strange attractor},}\ }\href@noop {} {\bibfield  {journal}
  {\bibinfo  {journal} {Philos. Trans. R. Soc. London, Ser. A}\ }\textbf
  {\bibinfo {volume} {292}},\ \bibinfo {pages} {419} (\bibinfo {year}
  {1979})}\BibitemShut {NoStop}%
\bibitem [{\citenamefont {Guckenheimer}\ and\ \citenamefont
  {Holmes}(1983)}]{guckenheimer1983}%
  \BibitemOpen
  \bibfield  {author} {\bibinfo {author} {\bibfnamefont {J.}~\bibnamefont
  {Guckenheimer}}\ and\ \bibinfo {author} {\bibfnamefont {P.}~\bibnamefont
  {Holmes}},\ }\href@noop {} {\emph {\bibinfo {title} {Nonlinear Oscillations,
  Dynamical Systems, and Bifurcations of Vector Fields}}}\ (\bibinfo
  {publisher} {Springer},\ \bibinfo {address} {New York},\ \bibinfo {year}
  {1983})\BibitemShut {NoStop}%
\bibitem [{\citenamefont {Marti}\ and\ \citenamefont
  {Leonel}(2026{\natexlab{a}})}]{marti2026apd}%
  \BibitemOpen
  \bibfield  {author} {\bibinfo {author} {\bibfnamefont {A.~C.}\ \bibnamefont
  {Marti}}\ and\ \bibinfo {author} {\bibfnamefont {E.~D.}\ \bibnamefont
  {Leonel}},\ }\href@noop {} {\enquote {\bibinfo {title} {Antiperiodicity in
  the {D}uffing--{H}olmes oscillator: Symmetry origin, parity selection, and
  transitions},}\ } (\bibinfo {year} {2026}{\natexlab{a}}),\ \Eprint
  {https://arxiv.org/abs/2607.05604} {arXiv:2607.05604} \BibitemShut {NoStop}%
\bibitem [{\citenamefont {Sprott}(2010)}]{sprott2010}%
  \BibitemOpen
  \bibfield  {author} {\bibinfo {author} {\bibfnamefont {J.~C.}\ \bibnamefont
  {Sprott}},\ }\href {https://doi.org/10.1142/7183} {\emph {\bibinfo {title}
  {Elegant Chaos: Algebraically Simple Chaotic Flows}}}\ (\bibinfo  {publisher}
  {World Scientific},\ \bibinfo {address} {Singapore},\ \bibinfo {year}
  {2010})\BibitemShut {NoStop}%
\bibitem [{\citenamefont {Matsumoto}(1984)}]{matsumoto1984}%
  \BibitemOpen
  \bibfield  {author} {\bibinfo {author} {\bibfnamefont {T.}~\bibnamefont
  {Matsumoto}},\ }\bibfield  {title} {\enquote {\bibinfo {title} {A chaotic
  attractor from {C}hua's circuit},}\ }\href
  {https://doi.org/10.1109/TCS.1984.1085459} {\bibfield  {journal} {\bibinfo
  {journal} {IEEE Trans. Circuits Syst.}\ }\textbf {\bibinfo {volume} {31}},\
  \bibinfo {pages} {1055--1058} (\bibinfo {year} {1984})}\BibitemShut {NoStop}%
\bibitem [{\citenamefont {Chua}, \citenamefont {Komuro},\ and\ \citenamefont
  {Matsumoto}(1986)}]{chua1986}%
  \BibitemOpen
  \bibfield  {author} {\bibinfo {author} {\bibfnamefont {L.~O.}\ \bibnamefont
  {Chua}}, \bibinfo {author} {\bibfnamefont {M.}~\bibnamefont {Komuro}},\ and\
  \bibinfo {author} {\bibfnamefont {T.}~\bibnamefont {Matsumoto}},\ }\bibfield
  {title} {\enquote {\bibinfo {title} {The double scroll family},}\ }\href
  {https://doi.org/10.1109/TCS.1986.1085869} {\bibfield  {journal} {\bibinfo
  {journal} {IEEE Trans. Circuits Syst.}\ }\textbf {\bibinfo {volume} {33}},\
  \bibinfo {pages} {1072--1118} (\bibinfo {year} {1986})}\BibitemShut {NoStop}%
\bibitem [{\citenamefont {Chossat}\ and\ \citenamefont
  {Golubitsky}(1988)}]{chossat1988}%
  \BibitemOpen
  \bibfield  {author} {\bibinfo {author} {\bibfnamefont {P.}~\bibnamefont
  {Chossat}}\ and\ \bibinfo {author} {\bibfnamefont {M.}~\bibnamefont
  {Golubitsky}},\ }\bibfield  {title} {\enquote {\bibinfo {title}
  {Symmetry-increasing bifurcation of chaotic attractors},}\ }\href@noop {}
  {\bibfield  {journal} {\bibinfo  {journal} {Physica D}\ }\textbf {\bibinfo
  {volume} {32}},\ \bibinfo {pages} {423} (\bibinfo {year} {1988})}\BibitemShut
  {NoStop}%
\bibitem [{\citenamefont {Melbourne}, \citenamefont {Dellnitz},\ and\
  \citenamefont {Golubitsky}(1993)}]{melbourne1993}%
  \BibitemOpen
  \bibfield  {author} {\bibinfo {author} {\bibfnamefont {I.}~\bibnamefont
  {Melbourne}}, \bibinfo {author} {\bibfnamefont {M.}~\bibnamefont
  {Dellnitz}},\ and\ \bibinfo {author} {\bibfnamefont {M.}~\bibnamefont
  {Golubitsky}},\ }\bibfield  {title} {\enquote {\bibinfo {title} {The
  structure of symmetric attractors},}\ }\href@noop {} {\bibfield  {journal}
  {\bibinfo  {journal} {Arch. Ration. Mech. Anal.}\ }\textbf {\bibinfo {volume}
  {123}},\ \bibinfo {pages} {75} (\bibinfo {year} {1993})}\BibitemShut
  {NoStop}%
\bibitem [{\citenamefont {Barany}, \citenamefont {Dellnitz},\ and\
  \citenamefont {Golubitsky}(1993)}]{barany1993}%
  \BibitemOpen
  \bibfield  {author} {\bibinfo {author} {\bibfnamefont {E.}~\bibnamefont
  {Barany}}, \bibinfo {author} {\bibfnamefont {M.}~\bibnamefont {Dellnitz}},\
  and\ \bibinfo {author} {\bibfnamefont {M.}~\bibnamefont {Golubitsky}},\
  }\bibfield  {title} {\enquote {\bibinfo {title} {Detecting the symmetry of
  attractors},}\ }\href@noop {} {\bibfield  {journal} {\bibinfo  {journal}
  {Physica D}\ }\textbf {\bibinfo {volume} {67}},\ \bibinfo {pages} {66}
  (\bibinfo {year} {1993})}\BibitemShut {NoStop}%
\bibitem [{\citenamefont {Schneider}\ and\ \citenamefont
  {Grassberger}(1997)}]{schneider1997}%
  \BibitemOpen
  \bibfield  {author} {\bibinfo {author} {\bibfnamefont {P.}~\bibnamefont
  {Schneider}}\ and\ \bibinfo {author} {\bibfnamefont {P.}~\bibnamefont
  {Grassberger}},\ }\bibfield  {title} {\enquote {\bibinfo {title} {Studying
  attractor symmetries by means of cross-correlation sums},}\ }\href
  {https://doi.org/10.1088/0951-7715/10/3/009} {\bibfield  {journal} {\bibinfo
  {journal} {Nonlinearity}\ }\textbf {\bibinfo {volume} {10}},\ \bibinfo
  {pages} {749--762} (\bibinfo {year} {1997})}\BibitemShut {NoStop}%
\bibitem [{\citenamefont {Kantz}(1994)}]{kantz1994}%
  \BibitemOpen
  \bibfield  {author} {\bibinfo {author} {\bibfnamefont {H.}~\bibnamefont
  {Kantz}},\ }\bibfield  {title} {\enquote {\bibinfo {title} {Quantifying the
  closeness of fractal measures},}\ }\href
  {https://doi.org/10.1103/PhysRevE.49.5091} {\bibfield  {journal} {\bibinfo
  {journal} {Phys. Rev. E}\ }\textbf {\bibinfo {volume} {49}},\ \bibinfo
  {pages} {5091--5097} (\bibinfo {year} {1994})}\BibitemShut {NoStop}%
\bibitem [{\citenamefont {Cisternas}(2025)}]{cisternas2025}%
  \BibitemOpen
  \bibfield  {author} {\bibinfo {author} {\bibfnamefont {J.}~\bibnamefont
  {Cisternas}},\ }\bibfield  {title} {\enquote {\bibinfo {title}
  {Classification of symmetric attractors based on optimal transport theory},}\
  }\href {https://doi.org/10.1063/5.0255249} {\bibfield  {journal} {\bibinfo
  {journal} {Chaos}\ }\textbf {\bibinfo {volume} {35}},\ \bibinfo {pages}
  {053154} (\bibinfo {year} {2025})}\BibitemShut {NoStop}%
\bibitem [{\citenamefont {Ghanem}, \citenamefont {Chang},\ and\ \citenamefont
  {Mrad}(2025)}]{ghanem2025}%
  \BibitemOpen
  \bibfield  {author} {\bibinfo {author} {\bibfnamefont {Z.}~\bibnamefont
  {Ghanem}}, \bibinfo {author} {\bibfnamefont {H.}~\bibnamefont {Chang}},\ and\
  \bibinfo {author} {\bibfnamefont {P.}~\bibnamefont {Mrad}},\ }\href@noop {}
  {\enquote {\bibinfo {title} {A {B}ayesian framework for symmetry inference in
  chaotic attractors},}\ } (\bibinfo {year} {2025}),\ \Eprint
  {https://arxiv.org/abs/2510.16509} {arXiv:2510.16509 [stat.ML]} \BibitemShut
  {NoStop}%
\bibitem [{\citenamefont {Eckmann}, \citenamefont {Kamphorst},\ and\
  \citenamefont {Ruelle}(1987)}]{eckmann1987}%
  \BibitemOpen
  \bibfield  {author} {\bibinfo {author} {\bibfnamefont {J.-P.}\ \bibnamefont
  {Eckmann}}, \bibinfo {author} {\bibfnamefont {S.~O.}\ \bibnamefont
  {Kamphorst}},\ and\ \bibinfo {author} {\bibfnamefont {D.}~\bibnamefont
  {Ruelle}},\ }\bibfield  {title} {\enquote {\bibinfo {title} {Recurrence plots
  of dynamical systems},}\ }\href@noop {} {\bibfield  {journal} {\bibinfo
  {journal} {Europhys. Lett.}\ }\textbf {\bibinfo {volume} {4}},\ \bibinfo
  {pages} {973} (\bibinfo {year} {1987})}\BibitemShut {NoStop}%
\bibitem [{\citenamefont {Marwan}\ \emph {et~al.}(2007)\citenamefont {Marwan},
  \citenamefont {Romano}, \citenamefont {Thiel},\ and\ \citenamefont
  {Kurths}}]{marwan2007}%
  \BibitemOpen
  \bibfield  {author} {\bibinfo {author} {\bibfnamefont {N.}~\bibnamefont
  {Marwan}}, \bibinfo {author} {\bibfnamefont {M.~C.}\ \bibnamefont {Romano}},
  \bibinfo {author} {\bibfnamefont {M.}~\bibnamefont {Thiel}},\ and\ \bibinfo
  {author} {\bibfnamefont {J.}~\bibnamefont {Kurths}},\ }\bibfield  {title}
  {\enquote {\bibinfo {title} {Recurrence plots for the analysis of complex
  systems},}\ }\href@noop {} {\bibfield  {journal} {\bibinfo  {journal} {Phys.
  Rep.}\ }\textbf {\bibinfo {volume} {438}},\ \bibinfo {pages} {237} (\bibinfo
  {year} {2007})}\BibitemShut {NoStop}%
\bibitem [{\citenamefont {Marwan}\ and\ \citenamefont
  {Kurths}(2002)}]{marwan2002}%
  \BibitemOpen
  \bibfield  {author} {\bibinfo {author} {\bibfnamefont {N.}~\bibnamefont
  {Marwan}}\ and\ \bibinfo {author} {\bibfnamefont {J.}~\bibnamefont
  {Kurths}},\ }\bibfield  {title} {\enquote {\bibinfo {title} {Nonlinear
  analysis of bivariate data with cross recurrence plots},}\ }\href@noop {}
  {\bibfield  {journal} {\bibinfo  {journal} {Phys. Lett. A}\ }\textbf
  {\bibinfo {volume} {302}},\ \bibinfo {pages} {299} (\bibinfo {year}
  {2002})}\BibitemShut {NoStop}%
\bibitem [{\citenamefont {Girault}(2015)}]{girault2015}%
  \BibitemOpen
  \bibfield  {author} {\bibinfo {author} {\bibfnamefont {J.-M.}\ \bibnamefont
  {Girault}},\ }\bibfield  {title} {\enquote {\bibinfo {title} {Recurrence and
  symmetry of time series: {A}pplication to transition detection},}\ }\href
  {https://doi.org/10.1016/j.chaos.2015.04.010} {\bibfield  {journal} {\bibinfo
   {journal} {Chaos, Solitons Fractals}\ }\textbf {\bibinfo {volume} {77}},\
  \bibinfo {pages} {11--28} (\bibinfo {year} {2015})}\BibitemShut {NoStop}%
\bibitem [{\citenamefont {Marghoti}\ \emph {et~al.}(2024)\citenamefont
  {Marghoti}, \citenamefont {Prado}, \citenamefont {Lopes},\ and\ \citenamefont
  {Hirata}}]{marghoti2024}%
  \BibitemOpen
  \bibfield  {author} {\bibinfo {author} {\bibfnamefont {G.}~\bibnamefont
  {Marghoti}}, \bibinfo {author} {\bibfnamefont {T.~d.~L.}\ \bibnamefont
  {Prado}}, \bibinfo {author} {\bibfnamefont {S.~R.}\ \bibnamefont {Lopes}},\
  and\ \bibinfo {author} {\bibfnamefont {Y.}~\bibnamefont {Hirata}},\
  }\bibfield  {title} {\enquote {\bibinfo {title} {Involution symmetry
  quantification using recurrences},}\ }\href
  {https://doi.org/10.1103/PhysRevE.110.024203} {\bibfield  {journal} {\bibinfo
   {journal} {Phys. Rev. E}\ }\textbf {\bibinfo {volume} {110}},\ \bibinfo
  {pages} {024203} (\bibinfo {year} {2024})}\BibitemShut {NoStop}%
\bibitem [{\citenamefont {Marti}\ and\ \citenamefont
  {Leonel}(2026{\natexlab{b}})}]{marti2026rp}%
  \BibitemOpen
  \bibfield  {author} {\bibinfo {author} {\bibfnamefont {A.~C.}\ \bibnamefont
  {Marti}}\ and\ \bibinfo {author} {\bibfnamefont {E.~D.}\ \bibnamefont
  {Leonel}},\ }\href@noop {} {\enquote {\bibinfo {title} {Recurrence and
  anti-recurrence patterns reveal an antiperiodic fingerprint that survives
  into chaos in the {D}uffing--{H}olmes oscillator},}\ } (\bibinfo {year}
  {2026}{\natexlab{b}}),\ \bibinfo {note} {unpublished}\BibitemShut {NoStop}%
\bibitem [{\citenamefont {Gargiulo}\ \emph {et~al.}(2026)\citenamefont
  {Gargiulo}, \citenamefont {Guti{\'e}rrez}, \citenamefont {Tarigo},
  \citenamefont {Stari},\ and\ \citenamefont {Mart{\'i}}}]{gargiulo2026}%
  \BibitemOpen
  \bibfield  {author} {\bibinfo {author} {\bibfnamefont {P.~R.}\ \bibnamefont
  {Gargiulo}}, \bibinfo {author} {\bibfnamefont {C.}~\bibnamefont
  {Guti{\'e}rrez}}, \bibinfo {author} {\bibfnamefont {J.~P.}\ \bibnamefont
  {Tarigo}}, \bibinfo {author} {\bibfnamefont {C.}~\bibnamefont {Stari}},\ and\
  \bibinfo {author} {\bibfnamefont {A.~C.}\ \bibnamefont {Mart{\'i}}},\
  }\bibfield  {title} {\enquote {\bibinfo {title} {Experimental observation of
  chaotic and multistable dynamics in a {D}uffing--{H}olmes-type analog
  circuit: Antiperiodicity and attractor-coexistence signatures},}\ }\href@noop
  {} {\bibfield  {journal} {\bibinfo  {journal} {Chaos, Solitons Fractals}\
  }\textbf {\bibinfo {volume} {212}},\ \bibinfo {pages} {118992} (\bibinfo
  {year} {2026})}\BibitemShut {NoStop}%
\bibitem [{\citenamefont {Liu}\ and\ \citenamefont {Tegmark}(2022)}]{liu2022}%
  \BibitemOpen
  \bibfield  {author} {\bibinfo {author} {\bibfnamefont {Z.}~\bibnamefont
  {Liu}}\ and\ \bibinfo {author} {\bibfnamefont {M.}~\bibnamefont {Tegmark}},\
  }\bibfield  {title} {\enquote {\bibinfo {title} {Machine learning hidden
  symmetries},}\ }\href@noop {} {\bibfield  {journal} {\bibinfo  {journal}
  {Phys. Rev. Lett.}\ }\textbf {\bibinfo {volume} {128}},\ \bibinfo {pages}
  {180201} (\bibinfo {year} {2022})}\BibitemShut {NoStop}%
\bibitem [{\citenamefont {Calvo-Barl{\'e}s}, \citenamefont {Rodrigo},\ and\
  \citenamefont {Mart{\'\i}n-Moreno}(2025)}]{calvobarles2025}%
  \BibitemOpen
  \bibfield  {author} {\bibinfo {author} {\bibfnamefont {P.}~\bibnamefont
  {Calvo-Barl{\'e}s}}, \bibinfo {author} {\bibfnamefont {S.~G.}\ \bibnamefont
  {Rodrigo}},\ and\ \bibinfo {author} {\bibfnamefont {L.}~\bibnamefont
  {Mart{\'\i}n-Moreno}},\ }\bibfield  {title} {\enquote {\bibinfo {title}
  {Machine learning for detection of equivariant finite symmetry groups in
  dynamical systems},}\ }\href {https://doi.org/10.1088/2632-2153/ade04d}
  {\bibfield  {journal} {\bibinfo  {journal} {Mach. Learn.: Sci. Technol.}\
  }\textbf {\bibinfo {volume} {6}},\ \bibinfo {pages} {025058} (\bibinfo {year}
  {2025})}\BibitemShut {NoStop}%
\bibitem [{\citenamefont {Nikulchev}(2027)}]{nikulchev2027}%
  \BibitemOpen
  \bibfield  {author} {\bibinfo {author} {\bibfnamefont {E.}~\bibnamefont
  {Nikulchev}},\ }\bibfield  {title} {\enquote {\bibinfo {title} {Blind
  detection of symmetry in chaotic dynamical systems from time series},}\
  }\href {https://doi.org/10.1016/j.physleta.2026.132421} {\bibfield  {journal}
  {\bibinfo  {journal} {Phys. Lett. A}\ }\textbf {\bibinfo {volume} {603}},\
  \bibinfo {pages} {132421} (\bibinfo {year} {2027})}\BibitemShut {NoStop}%
\bibitem [{\citenamefont {Gretton}\ \emph {et~al.}(2007)\citenamefont
  {Gretton}, \citenamefont {Borgwardt}, \citenamefont {Rasch}, \citenamefont
  {Sch{\"o}lkopf},\ and\ \citenamefont {Smola}}]{gretton2007}%
  \BibitemOpen
  \bibfield  {author} {\bibinfo {author} {\bibfnamefont {A.}~\bibnamefont
  {Gretton}}, \bibinfo {author} {\bibfnamefont {K.~M.}\ \bibnamefont
  {Borgwardt}}, \bibinfo {author} {\bibfnamefont {M.}~\bibnamefont {Rasch}},
  \bibinfo {author} {\bibfnamefont {B.}~\bibnamefont {Sch{\"o}lkopf}},\ and\
  \bibinfo {author} {\bibfnamefont {A.~J.}\ \bibnamefont {Smola}},\ }\bibfield
  {title} {\enquote {\bibinfo {title} {A kernel method for the
  two-sample-problem},}\ }in\ \href@noop {} {\emph {\bibinfo {booktitle}
  {Advances in Neural Information Processing Systems 19}}}\ (\bibinfo
  {publisher} {MIT Press},\ \bibinfo {address} {Cambridge, MA},\ \bibinfo
  {year} {2007})\ p.\ \bibinfo {pages} {513}\BibitemShut {NoStop}%
\bibitem [{\citenamefont {Kessy}, \citenamefont {Lewin},\ and\ \citenamefont
  {Strimmer}(2018)}]{kessy2018}%
  \BibitemOpen
  \bibfield  {author} {\bibinfo {author} {\bibfnamefont {A.}~\bibnamefont
  {Kessy}}, \bibinfo {author} {\bibfnamefont {A.}~\bibnamefont {Lewin}},\ and\
  \bibinfo {author} {\bibfnamefont {K.}~\bibnamefont {Strimmer}},\ }\bibfield
  {title} {\enquote {\bibinfo {title} {Optimal whitening and decorrelation},}\
  }\href {https://doi.org/10.1080/00031305.2016.1277159} {\bibfield  {journal}
  {\bibinfo  {journal} {Am. Stat.}\ }\textbf {\bibinfo {volume} {72}},\
  \bibinfo {pages} {309--314} (\bibinfo {year} {2018})}\BibitemShut {NoStop}%
\bibitem [{\citenamefont {Metropolis}\ \emph {et~al.}(1953)\citenamefont
  {Metropolis}, \citenamefont {Rosenbluth}, \citenamefont {Rosenbluth},
  \citenamefont {Teller},\ and\ \citenamefont {Teller}}]{metropolis1953}%
  \BibitemOpen
  \bibfield  {author} {\bibinfo {author} {\bibfnamefont {N.}~\bibnamefont
  {Metropolis}}, \bibinfo {author} {\bibfnamefont {A.~W.}\ \bibnamefont
  {Rosenbluth}}, \bibinfo {author} {\bibfnamefont {M.~N.}\ \bibnamefont
  {Rosenbluth}}, \bibinfo {author} {\bibfnamefont {A.~H.}\ \bibnamefont
  {Teller}},\ and\ \bibinfo {author} {\bibfnamefont {E.}~\bibnamefont
  {Teller}},\ }\bibfield  {title} {\enquote {\bibinfo {title} {Equation of
  state calculations by fast computing machines},}\ }\href@noop {} {\bibfield
  {journal} {\bibinfo  {journal} {J. Chem. Phys.}\ }\textbf {\bibinfo {volume}
  {21}},\ \bibinfo {pages} {1087} (\bibinfo {year} {1953})}\BibitemShut
  {NoStop}%
\bibitem [{\citenamefont {Hastings}(1970)}]{hastings1970}%
  \BibitemOpen
  \bibfield  {author} {\bibinfo {author} {\bibfnamefont {W.~K.}\ \bibnamefont
  {Hastings}},\ }\bibfield  {title} {\enquote {\bibinfo {title} {{M}onte
  {C}arlo sampling methods using {M}arkov chains and their applications},}\
  }\href@noop {} {\bibfield  {journal} {\bibinfo  {journal} {Biometrika}\
  }\textbf {\bibinfo {volume} {57}},\ \bibinfo {pages} {97} (\bibinfo {year}
  {1970})}\BibitemShut {NoStop}%
\bibitem [{\citenamefont {Kirkpatrick}, \citenamefont {Gelatt},\ and\
  \citenamefont {Vecchi}(1983)}]{kirkpatrick1983}%
  \BibitemOpen
  \bibfield  {author} {\bibinfo {author} {\bibfnamefont {S.}~\bibnamefont
  {Kirkpatrick}}, \bibinfo {author} {\bibfnamefont {C.~D.}\ \bibnamefont
  {Gelatt}},\ and\ \bibinfo {author} {\bibfnamefont {M.~P.}\ \bibnamefont
  {Vecchi}},\ }\bibfield  {title} {\enquote {\bibinfo {title} {Optimization by
  simulated annealing},}\ }\href@noop {} {\bibfield  {journal} {\bibinfo
  {journal} {Science}\ }\textbf {\bibinfo {volume} {220}},\ \bibinfo {pages}
  {671} (\bibinfo {year} {1983})}\BibitemShut {NoStop}%
\bibitem [{\citenamefont {Lamb}\ and\ \citenamefont
  {Roberts}(1998)}]{lamb1998}%
  \BibitemOpen
  \bibfield  {author} {\bibinfo {author} {\bibfnamefont {J.~S.~W.}\
  \bibnamefont {Lamb}}\ and\ \bibinfo {author} {\bibfnamefont {J.~A.~G.}\
  \bibnamefont {Roberts}},\ }\bibfield  {title} {\enquote {\bibinfo {title}
  {Time-reversal symmetry in dynamical systems: A survey},}\ }\href@noop {}
  {\bibfield  {journal} {\bibinfo  {journal} {Physica D}\ }\textbf {\bibinfo
  {volume} {112}},\ \bibinfo {pages} {1} (\bibinfo {year} {1998})}\BibitemShut
  {NoStop}%
\bibitem [{\citenamefont {Datseris}(2018)}]{datseris2018}%
  \BibitemOpen
  \bibfield  {author} {\bibinfo {author} {\bibfnamefont {G.}~\bibnamefont
  {Datseris}},\ }\bibfield  {title} {\enquote {\bibinfo {title}
  {{DynamicalSystems.jl}: A {J}ulia software library for chaos and nonlinear
  dynamics},}\ }\href@noop {} {\bibfield  {journal} {\bibinfo  {journal} {J.
  Open Source Softw.}\ }\textbf {\bibinfo {volume} {3}},\ \bibinfo {pages}
  {598} (\bibinfo {year} {2018})}\BibitemShut {NoStop}%
\bibitem [{\citenamefont {Theiler}(1986)}]{theiler1986}%
  \BibitemOpen
  \bibfield  {author} {\bibinfo {author} {\bibfnamefont {J.}~\bibnamefont
  {Theiler}},\ }\bibfield  {title} {\enquote {\bibinfo {title} {Spurious
  dimension from correlation algorithms applied to limited time-series data},}\
  }\href@noop {} {\bibfield  {journal} {\bibinfo  {journal} {Phys. Rev. A}\
  }\textbf {\bibinfo {volume} {34}},\ \bibinfo {pages} {2427} (\bibinfo {year}
  {1986})}\BibitemShut {NoStop}%
\end{thebibliography}%

\end{document}